\documentclass[pdflatex,sn-nature]{sn-jnl}

\usepackage{graphicx}%
\usepackage{multirow}%
\usepackage{amsmath,amssymb,amsfonts}%
\usepackage{amsthm}%
\usepackage{mathrsfs}%
\usepackage[title]{appendix}%
\usepackage{xcolor}%
\usepackage{pdfpages}%
\usepackage{textcomp}%
\usepackage{manyfoot}%
\usepackage{booktabs}%
\usepackage{algorithm}%
\usepackage{algorithmicx}%
\usepackage{algpseudocode}%
\usepackage{listings}%

\theoremstyle{thmstyleone}%
\theoremstyle{thmstyletwo}%

\theoremstyle{thmstylethree}%

\begin{document}

\title[Article Title]{Spike tracking tunes a low-bandwidth analog feature for intracortical brain–computer interfaces}


\author[1]{\fnm{Peicheng} \sur{Wu}}\email{wu.6524@osu.edu}
\author[2]{\fnm{Mohammad} \sur{Moulod}}\email{moudol.1@osu.edu}
\author*[1,2]{\fnm{Lin} \sur{Du}}\email{du.1093@osu.edu}

\affil*[1]{\orgdiv{Department of Biomedical Engineering}, \orgname{The Ohio State University}, \orgaddress{\street{2255 Kenny Road}, \city{Columbus}, \postcode{43210}, \state{OH}, \country{USA}}}

\affil[2]{\orgdiv{Department of Neurological Surgery}, \orgname{The Ohio State University}, \orgaddress{\street{2255 Kenny Road}, \city{Columbus}, \postcode{43210}, \state{OH}, \country{USA}}}

\abstract{Intracortical brain--computer interfaces (iBCIs) require informative neural features to decode motions or intentions. Traditional threshold-crossing rates (TCRs) discard spikes below the threshold. Features built from filtering, rectification and integration avoid the threshold, but their frequency bands have been selected without a principled metric and their integration has not been examined systematically. We propose leaky-integrated spiking activity (LISA), a causal feature whose frequency band is set for each subject by a label-free metric, the spike-tracking signal-to-noise ratio (st-SNR), and whose RC integrator weights recent activity exponentially. Across five datasets from three species, the st-SNR band lay close to the best decoding band, the RC integrator improved decoding performance over a window of equal smoothing with recurrent and transformer decoders, and LISA achieved decoding performance comparable to or superior to that of other baselines. LISA can also be computed in the analog domain, reducing the bandwidth by $800\times$. These results demonstrate that LISA offers a promising low-bandwidth solution for next-generation, fully implantable wireless iBCI systems.}




\maketitle

\section{Introduction}\label{Intro}

Intracortical brain-computer interfaces (iBCIs) decode motion or intention by recording neural activity to bypass disrupted neural pathways. Over the past decades, iBCIs have emerged as a promising approach to restoring movement and communication in people with paralysis caused by spinal cord injury (SCI) or amyotrophic lateral sclerosis (ALS)~\cite{hochberg2006neuronal,restore_func,bouton2016restoring,flesher2021brain,gilja2015clinical,pandarinath2017high,willett2021handwriting,willett2023speech,card2024speech}. How neural activity is captured and turned into features for the decoder is therefore central to every iBCI.

Neurons communicate via transient action potentials (APs) that require high sampling rates to capture and sort into single units~\cite{fetz1969operant,Georgopoulos1527,christie2015comparison}. However, single-unit activity (SUA) is often lost over time following chronic implantation~\cite{sponheim2021longevity,barrese2013failure}, leading to degraded decoding performance. The threshold-crossing rate (TCR) offers an alternative feature that captures the multi-unit activity (MUA) of the neurons near each electrode~\cite{Fraser_2009,chestek2011longterm,christie2015comparison,trautmann2019accurate}. However, both sorted units and TCR utilize only part of the information in broadband recordings. Much of the neural activity, such as weak spikes or activity from neurons distant from the electrodes that do not cross the detection threshold, is missed by both features. Hence, recent studies have focused on neural feature extraction methods that can utilize more information from broadband recordings, such as entire spiking activity (ESA)~\cite{ESA_init}, which is a continuous signal processed by high-pass filtering, rectification and low-pass filtering of raw neural data and has shown consistent superiority in various decoding tasks~\cite{ESA_decoding}. Similarly, spike band power (SBP)~\cite{Nason2020ALB,NASON20213164}, which utilizes the 300--1000\,Hz band, yields decoding accuracy comparable to or better than that of SUA or MUA in complex behaviors. Most recently, the mean absolute $n$-th difference (MAND)~\cite{xu2026low}, which averages the absolute value of the $n$-th-order difference of raw neural signals, approximates high-pass filtering and rectification using only subtraction and absolute-value operations, achieving decoding performance comparable to that of ESA and SBP at a substantially lower computational cost. All these feature extraction methods share a processing pipeline of filtering, rectification and integration. However, these studies selected their filter bands without a principled criterion and did not analyze the processing chain systematically.

Another limitation is that these feature extraction methods still rely on digitized broadband neural signals for processing, whereas wireless iBCIs are constrained by the limited bandwidth and power budget of the wireless link~\cite{borton2013implantable,evenchen2020power}. One solution is the percutaneous wireless system, in which the electrode array is implanted in the cortex, while the electronics for amplification, digitization and wireless transmission are housed in an external headstage mounted on a skin-penetrating connector~\cite{wiBCISimeral2021,yin2014wireless,milton2020dynamic,berger2020wireless,hansmeyer2023home}. However, percutaneous wireless iBCI systems pose challenges for chronic implantation because of the persistent skin opening, and for fully implantable wireless iBCI systems, bandwidth and power consumption remain major limitations. This raises a critical question: can we further simplify neural feature extraction to reduce bandwidth requirements while maintaining high decoding accuracy? One solution is to move the processing into the analog domain, which dates back to early intracranial recordings in animals~\cite{buchwald1965comparison,weber1965technique} and was recently implemented on a wireless recording chip that rectified and integrated the spiking band for motor prediction~\cite{analog_iBCI_decoding}. However, the early studies treated MUA solely as an index of local population activity and did not evaluate it as a feature for motor decoding or iBCI tasks.

Hence, in this study, we propose leaky-integrated spiking activity (LISA), a compact neural feature whose frequency band is selected using a principled metric, the spike-tracking signal-to-noise ratio (st-SNR), and whose integration uses a first-order resistor--capacitor (RC) integrator that weights recent activity exponentially instead of weighting every sample in a window equally. Across five datasets spanning three species, we evaluated the decoding performance of LISA with long short-term memory (LSTM) networks and transformer decoders. Our results demonstrate that LISA achieves comparable or superior decoding performance across all datasets. In addition, LISA can be computed in the analog domain, enabling an 800-fold reduction in data rate with only a slight decrease in decoding performance. These findings indicate that LISA offers a promising solution for fully implantable wireless iBCIs, in which the stringent constraints on power and wireless bandwidth demand highly compact neural features. Moreover, as iBCIs are extended to record from a growing number of electrodes and brain regions, the cumulative savings in data rate afforded by LISA are expected to become even more significant.

\section{Results}\label{results}

\subsection{Spike-tracking signal-to-noise ratio}

\begin{figure}[t]
\centering
\includegraphics[width=1\textwidth]{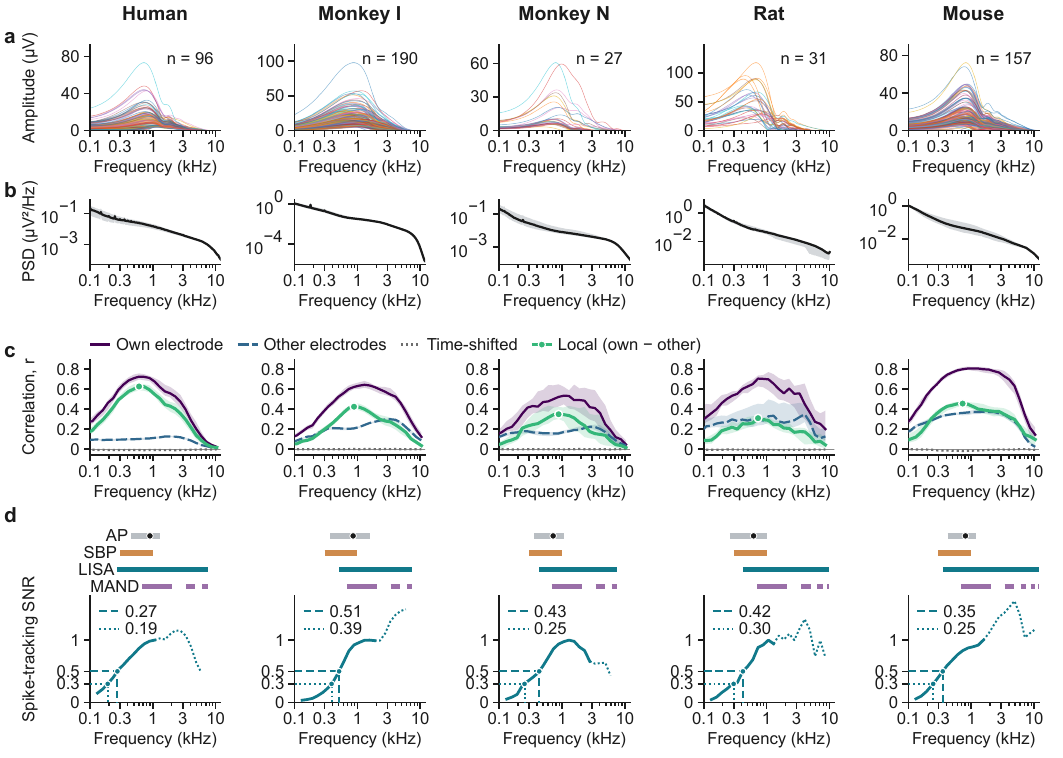}
\caption{\textbf{Spike-tracking SNR of the five datasets.}
\textbf{a} Frequency spectra of the averaged waveforms of all sorted units in one example session per dataset. Each trace represents one sorted unit, and $n$ indicates the unit count.
\textbf{b} Power spectral density (PSD) of the whole recording.
\textbf{c} Correlation between band amplitude and spike counts of the own electrode, other electrodes and time-shifted spikes; local tracking is the difference between own-electrode and other-electrode correlations (dot, peak). Shading indicates the 95\% confidence interval over electrodes.
\textbf{d} Spike-tracking SNR, normalized to its maximum at or below the frequency limit (dotted above it). Dashed and dotted lines mark 50\% (the corner) and 30\% of the maximum. Bars indicate the frequency bands used by AP (median $-3$~dB band in \textbf{a}), SBP, LISA and MAND.}
\label{fig:st-SNR}
\end{figure}

To identify the most informative frequency band in neural signals, we analyzed the frequency spectra of sorted units. We performed this analysis using five public datasets from humans~\cite{vanhoyland2025data}, nonhuman primates~\cite{o_doherty_2017_583331,NEURIPS2024_8c2e6bb1} and rodents~\cite{dandi:DANDI:000059_0.250624.0444,zempolich2026dandi001259} (Supplementary Table~1). The mean waveform of each single unit was used to obtain its amplitude spectrum (Fig.~\ref{fig:st-SNR}a). Then, the frequency band of each unit was defined by the frequencies at which its spectrum fell 3~dB below the peak. Across units, the median band extended from 450 to 1305~Hz in the human recording (peak 900~Hz, 96 units), from 366 to 1611~Hz in Monkey~I (peak 854~Hz, 190 units) and from 361 to 1084~Hz in Monkey~N (peak 723~Hz, 27 units). In the rodents, it extended from 260 to 1000~Hz in the rat (peak 620~Hz, 31 units) and from 420 to 1200~Hz in the mouse (peak 810~Hz, 157 units).

These bands show where the spectral energy of spikes is concentrated, but they give no measure of how well each band carries spiking information or tracks spiking activity. We therefore used a spike-tracking signal-to-noise ratio (st-SNR), taking as the signal the correlation between the band amplitude and the spike counts (Fig.~\ref{fig:st-SNR}c) and as the noise the band's power spectral density (PSD; Fig.~\ref{fig:st-SNR}b). The correlation between band amplitude and the electrode's own spike counts (own electrode) rose to a maximum between 0.6 and 1.3~kHz ($r = 0.54$--$0.81$) and fell off on both sides (Fig.~\ref{fig:st-SNR}c). However, part of this correlation was not specific to the electrode. The spike counts of other electrodes also correlated with the band amplitude (other electrodes), more weakly ($r = 0.13$--$0.38$) and with a maximum at higher frequencies, 1.6--4~kHz, reflecting activity shared across the array, including movement artifacts. The difference between the own-electrode and other-electrode correlations, which we call the local tracking $T_b$, peaked between 0.6 and 0.9~kHz ($r = 0.31$--$0.63$) and stayed above half its peak over a broad range, from about 0.2 to 4~kHz (to 6~kHz in the mouse). Circularly shifting the spike counts by 10~s removed the correlation at every frequency band ($r \approx 0$), indicating that the correlations depended on the temporal alignment between the spikes and the band amplitude. The background PSD fell steadily with frequency in every recording, approximately following a power law ($1/f^{\chi}$), as previously reported~\cite{miller2009power,donoghue2020parameterizing}, with no peak in the spike band: from 0.1 to 5~kHz it dropped by a factor of 70 to 580 (Fig.~\ref{fig:st-SNR}b).

The different trends of local spike tracking $T_b$ and the PSD show that the st-SNR is necessary. Tracking alone ignores how much background power each band carries, whereas the st-SNR accounts for both. An upper frequency limit is needed, however, because the background power keeps falling with frequency, particularly where the probe or the analog front end (AFE) has its own low-pass filter, as in Monkey~I, Monkey~N and the mouse. The st-SNR then rises at high frequencies, but such a rise reflects lower background power rather than improved spike tracking. We therefore set $f_\mathrm{lim}$ at the frequency where the background power fell 3~dB below its value at the band of maximum tracking, and normalized the st-SNR to its maximum at or below $f_\mathrm{lim}$. The frequency limit $f_\mathrm{lim}$ ranged from 1.1 to 2.8~kHz (human 1068~Hz, Monkey~I 1890~Hz, Monkey~N 2764~Hz, rat 1292~Hz, mouse 1562~Hz).

In every recording the normalized st-SNR rose steeply at low frequencies and leveled off well below the limit (Fig.~\ref{fig:st-SNR}d). We defined the high-pass filter corner as the frequency at which it first reached half its maximum: 273~Hz in the human recording, 511~Hz in Monkey~I, 433~Hz in Monkey~N, 420~Hz in the rat and 352~Hz in the mouse (191, 388, 253, 299 and 248~Hz at 30\,\%). The st-SNR calculated from sorted units was also tested, and its corners lay within 0.2 octave of these values (Supplementary Fig.~1). Whether these corners yield optimal decoding performance is tested in Fig.~\ref{fig:decoding}a. These corners did not consistently align with the waveform bands in Fig.~\ref{fig:st-SNR}a: the corner lay above the lower $-3$~dB edge of the unit spectra in Monkey~I (366~Hz), Monkey~N (361~Hz) and the rat (260~Hz), but below it in the human recording (450~Hz) and the mouse (420~Hz). This result agrees with a previous study~\cite{xu2026low}, which selected its frequency band based on decoding performance without explaining this discrepancy. In contrast, the st-SNR indicates an informative band without behavior labels or decoding results. The corner was also stable over time. In 30 sessions of Monkey~I recorded over seven months, the 95\,\% interval of the 50\,\% corner had a median width of 0.20 octave (range 0.07--0.90 octave) and contained the corner of the first session (511~Hz; interval 494--539~Hz) in 22 of 30 sessions (Supplementary Fig.~2a,b). LISA using the corner of the first session achieved decoding performance within 0.01 of that obtained using each session's best corner in 29 of 30 sessions with either ridge or kernel ridge regression (Supplementary Fig.~2c).

\subsection{Leaky-integrated spiking activity (LISA)}

\begin{figure}[t]
\centering
\includegraphics[width=1\textwidth]{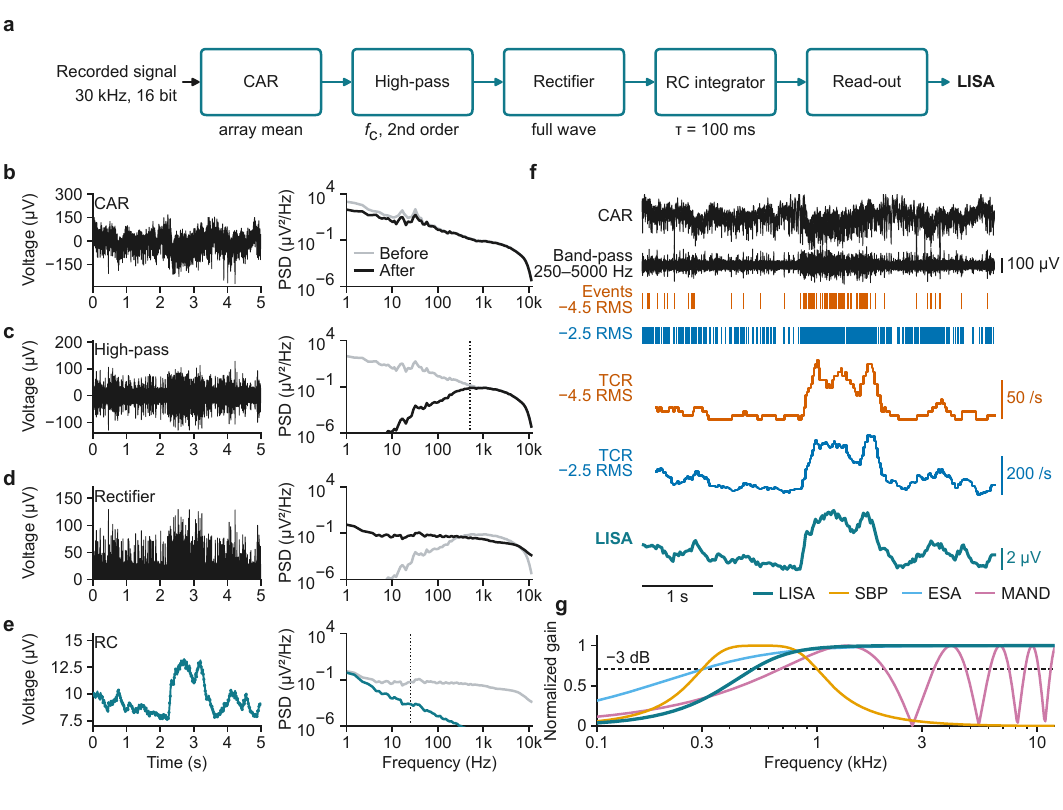}
\caption{\textbf{The LISA processing chain.}
\textbf{a} Steps of LISA, from the recorded broadband signal to the feature read every 20\,ms.
\textbf{b--e} Five seconds of one Monkey~I electrode after each step (left) and the power spectral density of the whole stretch (right; gray, before the step; black or teal, after it): common average reference (\textbf{b}), high-pass filter at the st-SNR corner of 511\,Hz (\textbf{c}, dotted line), full-wave rectifier (\textbf{d}) and RC integrator with $\tau = 100$\,ms (\textbf{e}; dotted line, half the 50\,Hz read-out rate).
\textbf{f} The same stretch with the threshold crossings at $-4.5$ and $-2.5$ times the RMS of the 250--5000\,Hz band-passed signal, the two crossing rates (200\,ms window) and LISA.
\textbf{g} Normalized magnitude responses of the filters of LISA (corner 511\,Hz), SBP, ESA and MAND; dashed line, $-3$\,dB.}\label{fig:LISA}
\end{figure}

LISA consists of a common average reference (CAR), a high-pass filter at the st-SNR corner, full-wave rectification and an RC integrator ($\tau = 100$\,ms) whose output is sampled every 20\,ms (Fig.~\ref{fig:LISA}a). In this study, every step was computed in software on the recorded broadband signal; its analog implementation is described below (Fig.~\ref{fig:circuit}). The CAR removes the common-mode signals shared by all channels, which are dominated by low frequencies, and thus reduces the low-frequency power in each channel's spectrum (Fig.~\ref{fig:LISA}b). The high-pass filter then removes the direct current (DC) component and attenuates the local field potential (LFP), cutting the power below the corner (511~Hz) by several orders of magnitude, while leaving the spike band unchanged (Fig.~\ref{fig:LISA}c). The full-wave rectifier converts negative signal values to positive values, so the spectrum becomes flat from 1~Hz upwards and the slow modulation of spiking appears as a low-frequency signal (Fig.~\ref{fig:LISA}d). Finally, the RC integrator ($\tau = 100$~ms) smooths this envelope. Its output preserves the slow modulation and attenuates the power above the Nyquist frequency of 25~Hz, so the analog-to-digital converter (ADC) can sample it at 50~Hz with reduced aliasing (Fig.~\ref{fig:LISA}e).

To evaluate what information LISA extracts from the raw neural signal, we compared it with a multi-unit measure, the threshold-crossing rate (TCR), computed from the same segment. The TCR was extracted from the raw signal by a common median reference, a 250--5000\,Hz band-pass filter and threshold crossings (Fig.~\ref{fig:LISA}f) at two thresholds: $-4.5$ and $-2.5$ times the root-mean-square (RMS) of the filtered signal. Both TCRs were counted over a $200$\,ms window moved in $20$\,ms steps to reduce noise, and LISA was sampled every $20$\,ms from its RC integrator, which averages white noise as much as a 200\,ms window. The $-4.5$\,RMS is a strict threshold which mainly detects the large APs of neurons close to the electrode and little noise. It is also the threshold most often used in intracortical BCIs. The $-2.5$\,RMS is a loose threshold which also detects the small APs of more distant neurons, but more noise. The limitation of TCR is that its threshold has to balance APs against noise: detecting more APs also means counting more noise. LISA, on the other hand, requires no threshold. It rectifies and integrates the whole spike band, so small APs, which the strict threshold ignores, also contribute in proportion to their amplitude. Consistent with this, the time course of LISA was similar to that of the $-2.5$\,RMS TCR (Fig.~\ref{fig:LISA}f). Across the datasets, the median correlation between LISA and TCR was 0.82--0.94 at thresholds of $-2$ to $-3$\,RMS, compared with 0.64--0.84 at $-4.5$\,RMS.

We also compared the frequency responses of the feature extraction methods (Fig.~\ref{fig:LISA}g). SBP~\cite{Nason2020ALB,NASON20213164} and ESA~\cite{ESA_decoding} have the same high-pass corner of 300\,Hz, but SBP also has a low-pass filter at 1000\,Hz. MAND~\cite{xu2026low} has a higher high-pass corner, but its response is steep at low frequencies and loses part of the frequency band because of its digital differencing. The high-pass corner of LISA is set by the st-SNR, and its passband stays flat above the transition band. The ablation evaluation results are in Supplementary Table~2.

\subsection{Decoding performance of LISA}

\begin{figure}[t]
\centering
\includegraphics[width=1\textwidth]{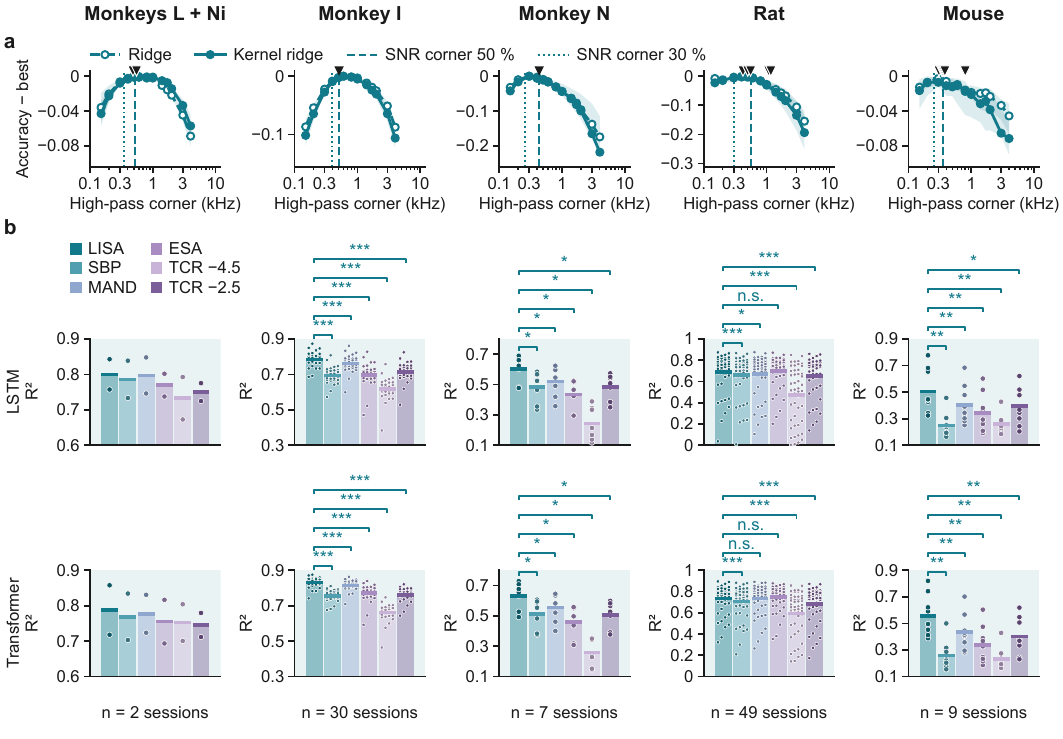}
\caption{\textbf{Decoding performance of LISA.}
\textbf{a} Fold-mean $R^2$ of LISA against its high-pass corner, relative to each session's best corner, with ridge (open circles) and kernel ridge regression (filled); lines, median over sessions; shading, interquartile range. Vertical lines, corners at 50\% (dashed) and 30\% (dotted) of the maximal st-SNR; triangles, the corners of LISA in \textbf{b}.
\textbf{b} Fold-mean $R^2$ of LISA and the baselines decoded with the LSTM (top) and the transformer with a 1\,s context (bottom); bars, mean over sessions; dots, sessions. Brackets, two-sided exact Wilcoxon signed-rank test of LISA against each baseline (*$P<0.05$, **$P<0.01$, ***$P<0.001$; n.s., not significant); no test for Monkeys L and Ni (two sessions).}\label{fig:decoding}
\end{figure}

We evaluated decoding performance on five datasets from three species: monkeys L and Ni~\cite{brochier2018massively} (2 sessions; grip and load force in a reach-to-grasp task), monkey I~\cite{o_doherty_2017_583331} (30 sessions; two-dimensional cursor velocity), monkey N~\cite{NEURIPS2024_8c2e6bb1} (7 sessions; two-dimensional finger velocity), five rats~\cite{dandi:DANDI:000059_0.250624.0444} (49 sessions; running speed) and eight mice~\cite{zempolich2026dandi001259} (nine sessions; lever velocity, secondary motor cortex). Five other features were compared: SBP~\cite{Nason2020ALB}, MAND~\cite{xu2026low}, ESA~\cite{ESA_decoding}, TCR ($-4.5$\,RMS) and TCR ($-2.5$\,RMS). Every feature was sampled at the same 20\,ms intervals and smoothed to reduce noise: SBP, both TCRs and MAND were averaged over a 200\,ms window, ESA over the 256\,ms window specified in its original description, and LISA by its RC integrator ($\tau=100$\,ms).

For LISA, we first varied the high-pass corner from 150\,Hz to 4\,kHz to test whether the st-SNR identifies the most informative band (Fig.~\ref{fig:decoding}a). Two closed-form decoders, ridge regression (linear) and kernel ridge regression (nonlinear), were used, so that the decoding performance at each corner did not depend on a training schedule or random initialization. In every dataset, decoding accuracy formed a peak with a plateau one to almost three octaves wide, defined as accuracy within 0.01 of each session's best (Fig.~\ref{fig:decoding}a). Above the plateau, accuracy fell steeply, by 0.05--0.17 at 4\,kHz (ridge, median over sessions). Below it, accuracy fell by 0.03--0.09 at 150\,Hz in the three monkey datasets, but only by 0.01 in the rat and the mouse. LISA at its own corner chosen by 50\% st-SNR came within 0.01 of the session's best in 38 of the 39 monkey sessions with kernel ridge regression (37 with ridge regression). No single fixed corner performed better: the best of them, 500\,Hz, came within 0.01 of each session's best in 36 (ridge) and 32 (kernel ridge) sessions. In the mouse, LISA at this corner fell short of the session's best by a median of 0.004 (ridge) and 0.007 (kernel ridge), and came within 0.01 of the best in 5 of its 9 sessions with either decoder. The largest difference was observed in the rat, with a median decrease of 0.019 (ridge) and 0.020 (kernel ridge). However, the corners at 30\% and 50\% st-SNR still identified the approximate location of the plateau: on the median curves of every dataset, both lay within 0.01 of the best with either decoder (Fig.~\ref{fig:decoding}a).

Then, we compared the features with two widely used temporal neural-network decoders, a long short-term memory (LSTM) network and a causal transformer with a 1~s context. Each network used one fixed set of hyperparameters for every feature and the same five folds by trial, with $R^2$ computed on each test fold and averaged over the five folds (Fig.~\ref{fig:decoding}b). The Monkeys~L + Ni dataset has only two sessions, too few for a statistical test (with two sessions the two-sided Wilcoxon signed-rank test cannot give $P$ below 0.5); there LISA had the highest mean $R^2$ with both decoders (LSTM 0.800, MAND 0.797; transformer 0.788, MAND 0.777). For Monkey~I, Monkey~N and the mouse, LISA achieved the highest mean $R^2$ with both decoders (LSTM: 0.785, 0.601 and 0.504; transformer: 0.830, 0.631 and 0.558). In these three datasets, LISA outperformed every baseline in every session, except MAND in Monkey~I with both decoders (29 of 30 sessions with the LSTM and 28 of 30 with the transformer) and, in the mouse, TCR at $-2.5\times$ RMS with both decoders and MAND with the transformer (8 of 9 sessions each). Margins over sessions are given below as the Hodges--Lehmann estimate with its exact 95\% confidence interval (CI) and $P$ from the two-sided exact Wilcoxon signed-rank test across sessions. In Monkey~I ($P = 1.9\times10^{-9}$ for every comparison, the smallest value the test can give with 30 sessions, except where stated), the margins with the LSTM and the transformer respectively were 0.022 ($[0.018, 0.026]$, $P = 5.6\times10^{-9}$) and 0.015 ($[0.012, 0.018]$, $P = 1.2\times10^{-5}$) over MAND, 0.082 ($[0.072, 0.094]$) and 0.055 ($[0.050, 0.061]$) over ESA, 0.091 ($[0.085, 0.098]$) and 0.074 ($[0.070, 0.078]$) over SBP, 0.067 ($[0.060, 0.076]$) and 0.068 ($[0.064, 0.072]$) over TCR at $-2.5\times$ RMS, and 0.165 ($[0.153, 0.176]$) and 0.166 ($[0.157, 0.174]$) over TCR at $-4.5\times$ RMS. In Monkey~N ($P = 0.016$ for every comparison, the smallest value with seven sessions) they were 0.079 ($[0.052, 0.111]$) and 0.076 ($[0.052, 0.096]$) over MAND, 0.167 ($[0.149, 0.182]$) and 0.172 ($[0.139, 0.196]$) over ESA, 0.116 ($[0.093, 0.137]$) and 0.118 ($[0.095, 0.148]$) over SBP, 0.116 ($[0.098, 0.135]$) and 0.125 ($[0.103, 0.145]$) over TCR at $-2.5\times$ RMS, and 0.354 ($[0.306, 0.410]$) and 0.375 ($[0.340, 0.405]$) over TCR at $-4.5\times$ RMS. In the mouse ($P = 0.0039$, the smallest value with nine sessions, except where stated) they were 0.100 ($[0.061, 0.149]$) and 0.132 ($[0.067, 0.176]$, $P = 0.0078$) over MAND, 0.153 ($[0.108, 0.225]$) and 0.220 ($[0.151, 0.295]$) over ESA, 0.251 ($[0.158, 0.342]$) and 0.298 ($[0.193, 0.388]$) over SBP, 0.119 ($[0.050, 0.168]$, $P = 0.012$) and 0.176 ($[0.092, 0.222]$, $P = 0.0078$) over TCR at $-2.5\times$ RMS, and 0.244 ($[0.153, 0.350]$) and 0.324 ($[0.236, 0.410]$) over TCR at $-4.5\times$ RMS. For the rat, the mean $R^2$ of LISA, MAND and ESA differed by at most 0.028 with the LSTM (0.671--0.699) and by at most 0.013 with the transformer (0.734--0.747). With the LSTM and the transformer respectively, LISA's margins were 0.010 ($[0.001, 0.019]$, $P = 0.038$) and 0.001 ($[-0.004, 0.007]$, $P = 0.74$) over MAND, and $-0.001$ ($[-0.012, 0.008]$, $P = 0.71$) and $-0.006$ ($[-0.013, 0.000]$, $P = 0.058$) over ESA. LISA was thus above MAND with the LSTM only (higher in 32 of 49 sessions), and we found no credible evidence of a difference from ESA, although with the transformer ESA was higher in 31 of 49 sessions. LISA's margins were 0.026 ($[0.018, 0.034]$, $P = 6.0\times10^{-7}$) and 0.026 ($[0.019, 0.035]$, $P = 6.0\times10^{-11}$) over SBP, 0.031 ($[0.022, 0.044]$, $P = 2.1\times10^{-6}$) and 0.046 ($[0.037, 0.060]$, $P = 6.0\times10^{-13}$) over TCR at $-2.5\times$ RMS, and 0.200 ($[0.140, 0.259]$, $P = 3.2\times10^{-12}$) and 0.132 ($[0.100, 0.169]$, $P = 3.6\times10^{-15}$) over TCR at $-4.5\times$ RMS.

\subsection{The RC integrator improves decoding with temporal decoders}

\begin{figure}[t]
\centering
\includegraphics[width=1\textwidth]{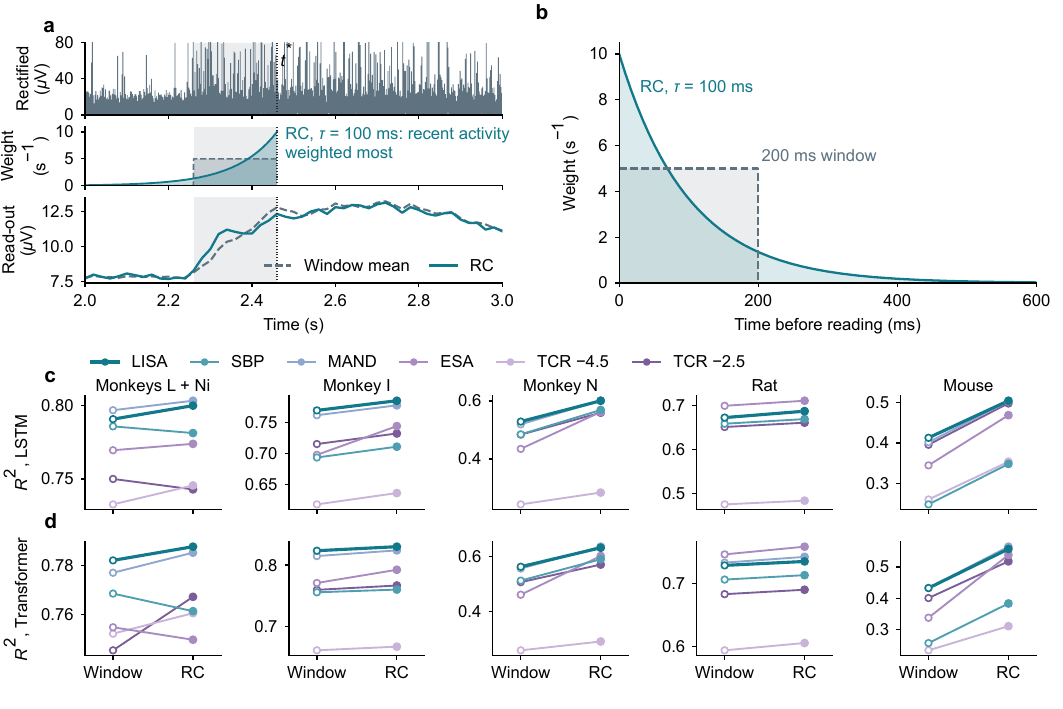}
\caption{\textbf{Exponential versus equal weighting of the rectified signal.}
\textbf{a} One second of the segment of Fig.~\ref{fig:LISA}: rectified signal (top), the weights that a reading at $t^{*}$ gives to past activity under a 200\,ms window (gray) and under the RC integrator with $\tau = 100$\,ms (teal) (middle), and the two read-outs every 20\,ms (bottom).
\textbf{b} Weight against time before the reading; the RC and the window of $T = 2\tau$ average white noise to the same variance.
\textbf{c,d} Mean $R^2$ of each feature on its window mean (open circles; 256\,ms for ESA, 200\,ms otherwise) and with an RC of $\tau = 100$\,ms (filled circles), decoded with the LSTM (\textbf{c}) and the transformer (\textbf{d}); $n = 2$, 30, 7, 49 and 9 sessions. Statistics, including other time constants, are in Supplementary Data~1.}\label{fig:rc}
\end{figure}

Previous studies used integration to reduce the noise level~\cite{Nason2020ALB, ESA_decoding, xu2026low}. However, their window integration has two limitations: (i) a sample stops contributing abruptly once it leaves the window, and (ii) every sample within the window carries the same weight, regardless of how recent it is. Hence, LISA replaces the window with a first-order RC integrator ($\tau=100$\,ms), whose weights decay smoothly and exponentially with the age of the activity, so that the most recent activity counts most. The estimate thus follows changes in firing more closely, while older activity still contributes to the average. The two integrators weighted past activity differently but reduced white noise equally ($T = 2\tau$; Fig.~\ref{fig:rc}b and Methods), and therefore produced different read-outs from the same signal: when activity rose, the RC reading followed the change earlier than the mean over a 200\,ms window (Fig.~\ref{fig:rc}a, b).

We then compared the RC with $\tau = 100$\,ms and the 200\,ms window using the LSTM and transformer decoders (Fig.~\ref{fig:rc}c, d). Replacing the 200\,ms window of LISA with its RC raised the mean $R^2$ in every dataset and with both decoders, by 0.007 to 0.016 in Monkey~I, 0.006 to 0.014 in the rat, 0.006 to 0.009 in Monkeys~L and Ni, 0.07 in Monkey~N and 0.09 to 0.12 in the mouse. The baselines gained in the same way: with the RC, every baseline decoded better in Monkeys~I and N, the rat and the mouse, most in Monkey~N (by up to 0.14) and the mouse (by up to 0.20) and least in the rat (by 0.007 to 0.015). With the same integrator, LISA and MAND decoded at the same level, within 0.01 in every dataset, whereas LISA remained ahead of SBP (by 0.019 to 0.17) and of both threshold-crossing rates. ESA with the RC was ahead of LISA in the rat (by 0.024) but behind it in the other datasets.

\subsection{Analog implementation of LISA}

\begin{figure}[t]
\centering
\includegraphics[width=1\textwidth]{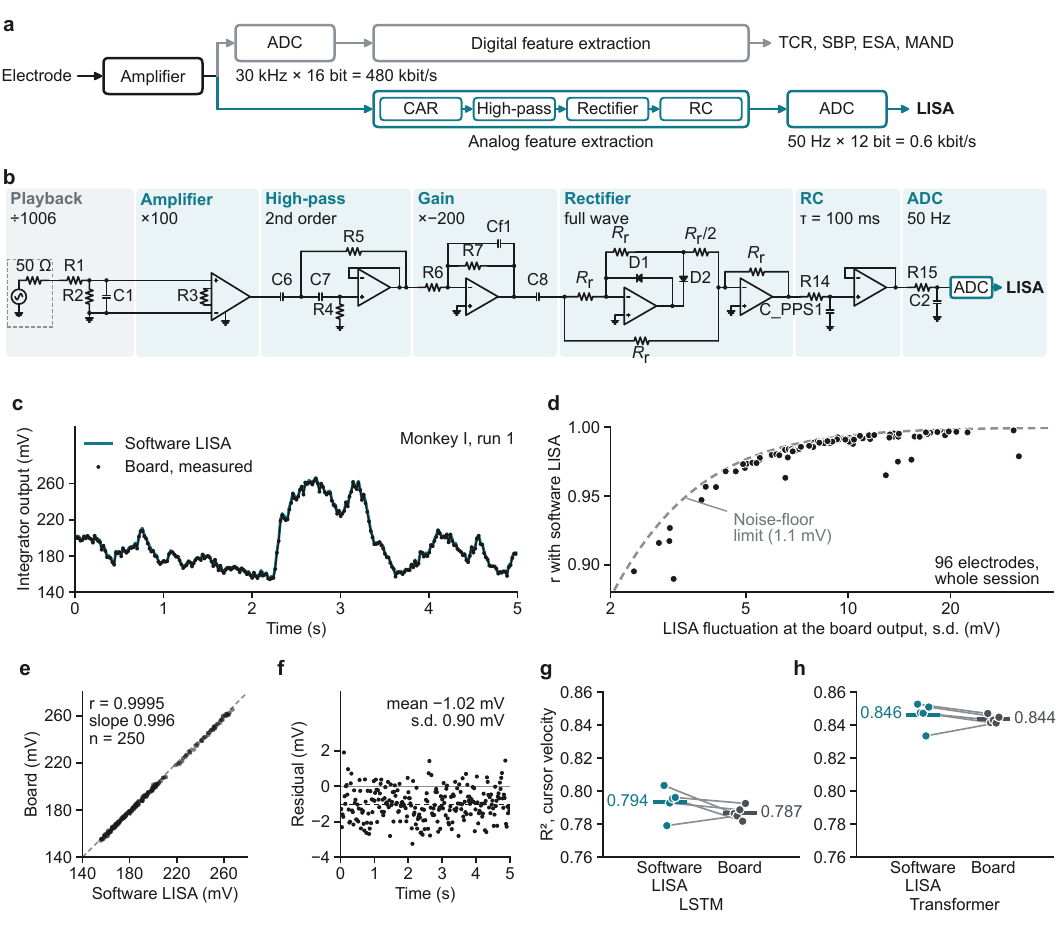}
\caption{\textbf{A discrete analog circuit reproduces software LISA.}
\textbf{a} Digital route of the baselines (broadband conversion at 30\,kHz) and analog route of LISA (conversion at 50\,Hz).
\textbf{b} The single-channel circuit, from the playback attenuator (test equipment, gray) to the ADC; the common average reference was applied in software before playback. Component values, Supplementary Table~3.
\textbf{c} Five seconds of circuit readings from one Monkey~I electrode (dots) and software LISA of the same samples (line), with no fitted gain or offset.
\textbf{d} Correlation between circuit readings and software LISA for the 96 electrodes of a whole session, against the s.d.\ of LISA; dashed line, the limit set by a readout noise of 1.1\,mV.
\textbf{e} Circuit readings against software LISA for the readings of \textbf{c}; dashed line, identity.
\textbf{f} Residual (circuit minus software) of the readings in \textbf{c}.
\textbf{g,h} $R^2$ of cursor velocity decoded from software LISA and from the circuit with the LSTM (\textbf{g}) and the transformer (\textbf{h}); dots, five initializations, joined by lines; bars and numbers, means.}\label{fig:circuit}
\end{figure}

LISA can also be extended to the analog domain, which can relieve the bandwidth limitation of fully implantable iBCI systems. The baseline features are computed from the broadband signal, so every channel must first be digitized at about 30\,kHz and 16\,bits (Fig.~\ref{fig:circuit}a). In contrast, every step of LISA after the common average reference, namely high-pass filtering, full-wave rectification and RC integration, can be performed by standard analog circuits before the ADC (Methods). The RC integrator is itself a low-pass filter with a $-3$\,dB frequency of $1/(2\pi\tau) \approx 1.6$\,Hz and integrates continuously between readings, so its output can be digitized every 20\,ms without losing the spikes that occur between readings. The ADC therefore samples each channel at 50\,Hz with 12\,bits instead of 30\,kHz with 16\,bits, reducing the data rate per channel 800-fold, from 480 to 0.6\,kbit/s.

However, the public datasets had already been recorded and digitized as broadband signals, so in this study LISA was computed in software rather than on a circuit. To validate our processing pipeline, we built a discrete single-channel circuit prototype that performs the same feature extraction in hardware (Fig.~\ref{fig:circuit}b). Because our waveform generator cannot produce microvolt-level signals with a sufficiently low noise floor, each signal was played back at 1006 times its recorded amplitude and attenuated by the same factor with a resistive divider at the circuit input, so that the circuit received it at its original microvolt level. After the attenuator, the signal passed through an instrumentation amplifier with a gain of 100, a second-order high-pass filter, an inverting amplifier with a gain of 200, a precision full-wave rectifier and an RC integrator before the ADC. More details are in Supplementary Table~3. The corner of each recording, and that of the circuit for the recordings replayed through it, are in Supplementary Table~4.

We replayed a 5~s segment of a Monkey~I recording and compared the circuit readings (black dots) with the output of our software LISA (teal line). Across the 250 readings taken at 50~Hz, the Pearson correlation was $r = 0.9995$, with no gain or offset fitted (Fig.~\ref{fig:circuit}c,e). The residual (board minus software) had a root-mean-square value of 1.36~mV, about 1.2\% of the 111~mV range of the trace. Most of it was a constant offset of $-1.0$~mV (Fig.~\ref{fig:circuit}f). The remaining fluctuation had a standard deviation of 0.9~mV, close to the 0.76~mV noise of the board's readings at rest with the same wiring (generator connected, input at 0~V), and was therefore consistent with the noise floor of the readout. The other five recordings, each replayed with the resistors set to its own corner (355--549~Hz), gave correlations of 0.9975--0.9996 (Supplementary Fig.~3).

We also recorded one entire session of Monkey~I (441~s) through the board and compared the decoding performance of the circuit readings and software LISA with two decoders (Fig.~\ref{fig:circuit}g,h). With an LSTM, $R^2$ was 0.794 for software LISA and 0.787 for the board, and with a transformer with a 1~s context it was 0.846 and 0.844 (means over five random seeds). The board fell slightly below software LISA, but the difference was smaller than the spread between initializations. The software model therefore reproduces the decoding accuracy of the circuit within 0.01 for this session.

We also analyzed the correlation electrode by electrode. The median correlation over the 96 electrodes was $r = 0.989$ (minimum 0.890, maximum 0.998; Fig.~\ref{fig:circuit}d). Because the board adds white noise of 1.1\,mV, the correlation of each electrode depended on the size of its LISA fluctuation, which ranged from 2.3 to 31.8~mV (s.d. at the board output). Larger fluctuations gave higher correlations: most electrodes lay on the limit that this noise alone imposes (dashed line; median shortfall 0.003). Of the electrodes below it, some had the highest LISA levels and the largest fast ripple on the RC output, and others had low signal levels dominated by noise. These electrodes had little effect on decoding performance.

\section{Discussion}\label{discuss}

This study introduces leaky-integrated spiking activity (LISA), a compact neural feature computed by a common average reference (CAR), high-pass filtering, full-wave rectification and RC integration. Its high-pass corner is chosen for each recording, without behavioral labels, from the st-SNR, which measures how well each frequency band tracks the electrode's spiking against the background. Its RC integrator weights past activity exponentially rather than equally, so that the most recent activity receives the greatest weight. Across five datasets covering random-target reaching, center-out finger movements, reach-to-grasp, running and lever pressing tasks, its performance was comparable to or superior to that of the baselines (SBP, ESA, MAND and TCRs). SBP, ESA and MAND had been evaluated mainly in primates~\cite{Nason2020ALB,ESA_decoding,xu2026low}; here they were compared with LISA on the same footing in macaques, rats and mice. In addition, LISA can be computed in the analog domain, in which all steps are performed by circuits and the result is digitized only at the last step, at 50\,Hz with 12-bit resolution. This reduces the single-channel data rate 800-fold at a small cost in decoding accuracy ($R^2$ lower by 0.003--0.007). This enables the use of existing communication protocols, such as ISO 15693, for fully implantable wireless iBCI systems, which are limited by power and wireless bandwidth.

Compact features, including SBP, ESA, MAND and LISA, reflect amplitude-weighted local spiking activity~\cite{legatt1980averaged,Stark8387} without the threshold of the TCR, which loses weak spikes and the activity of distant neurons. The frequency band, however, sets how much each neuron's spikes, relative to the background, contribute to this sum, and so determines how much firing-rate information the feature carries. Previous compact features chose their bands in other ways. SBP~\cite{Nason2020ALB} used 300--1000\,Hz based on earlier decoding experience, and the spectrum of averaged spike waveforms was used only afterward to explain it (25\%--45\% of the energy lay in this band). ESA~\cite{ESA_init} set its cutoff without a stated criterion. The analog recording chip likewise used a fixed band of 180--950\,Hz~\cite{analog_iBCI_decoding}. MAND~\cite{xu2026low} examined the amplitude spectra of sorted units, but the band it selected by decoding performance (682--2045\,Hz) lay above their peak (near 850\,Hz). SBP and MAND therefore chose their bands based on decoding performance with labeled data. We introduced the st-SNR, which describes how well a band tracks the spike firing rate against the background noise. Because background power falls approximately as $1/f^{\chi}$ and spike power is also small at high frequencies, introducing an upper cutoff did not further improve decoding performance in our evaluation, so LISA uses a high-pass filter alone, which also keeps the analog chain simple. The st-SNR corner lay on the decoding plateau in the monkeys and close to it in the rodents, indicating that the st-SNR can identify an informative frequency band for each recording without labeled data.

Two forms of weighting can explain why LISA achieved high decoding performance. The first is amplitude weighting: filtering, rectification and integration capture amplitude-weighted spiking activity near the electrode, without a detection threshold. This is consistent with LISA decoding better than the TCRs, because it captures information that a threshold discards. The second is temporal weighting, specific to the RC integrator. Previous studies used an averaging window (200\,ms; 256\,ms for ESA) to reduce noise, which weights every sample within it equally and drops it abruptly at its edge. The RC integrator weights recent activity exponentially instead of weighting every sample in a window equally, so that older activity fades gradually rather than vanishing at the window edge. This allows LISA to respond more rapidly to recent changes in firing rate. Together, the two forms of weighting facilitate the extraction of neural dynamics by temporal decoders, contributing to the higher decoding accuracy.

To validate the analog implementation, we built a discrete circuit, which demonstrated the feasibility of analog LISA feature extraction. On a replayed Monkey~I segment the correlation was 0.9995, with a residual dominated by a constant offset of $-1.0$\,mV and by the readout noise, and decoding a whole session from the board gave $R^2$ values within 0.01 of those obtained in software (LSTM 0.787 versus 0.794; transformer 0.844 versus 0.846). Although the circuit lost a little decoding accuracy relative to the software model, the loss was small compared with the 800-fold reduction in data rate. A limitation is that the circuit processed one channel at a time, so the full 96-channel pipeline was not validated in hardware. After the reference, however, every channel passes through an identical and independent chain, so the single-channel implementation is sufficient to show that the chain can be built and read out as modeled. A multichannel implementation could be realized using an application-specific integrated circuit (ASIC), which is beyond the scope of this study.

Several limitations remain. First, all decoding was offline, on public recordings with five folds by trial; the benefit of LISA in closed-loop control remains to be tested. Second, the st-SNR needs a period of broadband recording to count threshold crossings and to estimate the background spectrum, so an implant would have to record broadband neural signals briefly before switching to the analog read-out, and its high-pass corner would have to be adjustable. In Monkey~I, however, the corner set on the first session stayed near the decoding optimum for seven months, which suggests that this calibration may not need to be repeated frequently. Third, the st-SNR corner approximated rather than matched the decoding optimum in the rats (median shortfall 0.019 with ridge regression). Fourth, the common average reference was applied in software before playback; in an analog implementation it has to be formed across channels before the rectifier, which requires additional circuitry.

In summary, LISA moves high-pass filtering, rectification and integration into the analog domain and digitizes the result only every 20\,ms, reducing the data rate 800-fold while matching or exceeding the decoding accuracy of digital features across five datasets from three species. Because its high-pass corner is set from the st-SNR of each recording, without behavioral labels or a trained decoder, the band can be chosen for a new recording before any decoder is calibrated, and the same procedure applied to new brain regions and species; in our data the corner came close to the decoding optimum in the monkeys and approximated it in the rodents. Frequency band selection independent of behavioral labels and a readout of a few hundred bits per second per channel are both suited to fully implantable wireless iBCIs, in which bandwidth and power limit the number of channels that can be recorded. As such systems record from more channels and more brain regions, an analog front end of this kind could help keep the data rate, and the power required for wireless transmission, within the limits of an implant.

\section{Methods}\label{method}
\subsection{Datasets}
The human dataset~\cite{vanhoyland2025single,vanhoyland2025data} came from patients with refractory epilepsy who underwent invasive monitoring as part of their presurgical workup. Four patients (two male, two female; aged 24--58 years) received a total of five 96-channel Utah arrays~\cite{maynard1997utah} (Blackrock Neurotech, USA) in the lateral occipital complex. The arrays were inserted through the craniotomy made for subdural grids and removed 14--16 days later. Three of the patients performed a flash suppression task. After a 300 ms fixation period, a face or place image was shown to the nondominant eye for 1000 ms while the dominant eye viewed a gray background. During the following 400 ms, a new image appeared in the dominant eye (flash suppression) or in both eyes, or the display stayed unchanged (control). Neural signals were sampled at 30 kHz through a Cereplex M headstage and a NeuroPort system. 

The second dataset~\cite{o_doherty_2017_583331} includes recordings from a macaque, monkey I (``Indy''), making self-paced reaches to targets arranged in a grid (e.g., $8\times8$), with no gaps between reaches and no pre-movement delay. Neural activity was recorded from primary motor cortex (M1) with a 96-channel Utah array, and some sessions added recordings from primary somatosensory cortex for 192 channels in total. Fingertip and target positions were sampled at 250 Hz. The full release contains 37 sessions from this animal over about 10 months, comprising roughly 20,000 reaches, and raw broadband recordings are available for 30 of these sessions. We used the 30 broadband sessions. Each holds the 96 M1 electrodes only, recorded by a TDT RZ2 at 24.4\,kHz. The decoded variable is the two-dimensional cursor velocity: the cursor position was low-passed at 10\,Hz (fourth-order Butterworth, forward and backward) and differentiated, and each reach, from one target change to the next, is a trial.

The third dataset~\cite{NASON20213164,NEURIPS2024_8c2e6bb1} came from a rhesus macaque with two 64-channel Utah arrays in the precentral gyrus, from which 96 channels were released. The monkey's fingers were placed in a manipulandum that allowed two independent movements: the index finger and the grouped middle, ring and small fingers. A virtual hand mirrored these movements on a screen, and colored dots cued the target position of each finger group. Trials followed a center-out-and-back design and lasted on the order of a second. Each group's position was normalized from full extension (0) to full flexion (1), with outward targets placed $\pm0.2$, $\pm0.3$ or $\pm0.4$ from the center (0.5). Neural signals were sampled at 30 kHz and finger kinematics at 1 kHz. The benchmark comprises a calibration (held-in) part over 10 days and four evaluation (held-out) parts over 26 days. We used the seven held-in sessions, because they are long enough for decoding (245--402\,s and 204--339 trials each), whereas the held-out sessions last 44--61\,s with 33--43 trials. Each session holds the 96 released channels, and sample times were taken from the file's timestamps (30.11\,kHz). The finger positions are released in 20\,ms bins. The decoded variable is the two-dimensional finger velocity (index; middle, ring and small together), obtained by low-passing each finger group's position at 10\,Hz (fourth-order Butterworth, forward and backward) and differentiating it.

The fourth dataset~\cite{brochier2018massively} was recorded from two rhesus macaques, one female (monkey L) and one male (monkey Ni, labeled N in the original publication), during an instructed delayed reach-to-grasp task performed with the left hand. Each monkey had a Utah array with 96 active electrodes (Blackrock Microsystems, USA) in the arm and hand region of the right M1, with the anterior electrodes likely reaching dorsal (L) or ventral (Ni) premotor cortex. Each trial began once the monkey pressed a table switch. A warning light came on after 400 ms, and 400 ms later a 300 ms cue indicated the grip (side or precision). After a further 1000 ms delay, a second cue indicated the force (low or high) and served as the go signal. The monkey then reached for the object, pulled it and held it for 500 ms to receive apple sauce. Signals were sampled at 30 kHz after 0.3--7500 Hz band-pass filtering. One session was published per monkey: 204 trials for L (135 correct) and 161 for Ni (142 correct). Only rewarded trials were used, each from trial start to reward.

The rat dataset~\cite{petersen2020cooling,dandi:DANDI:000059_0.250624.0444} came from five rats (MS10, MS12, MS13, MS21 and MS22) with silicon probes in dorsal hippocampal area CA1, recorded while the rats ran on a figure-eight maze and the medial septum was cooled in some periods. Wideband signals were sampled at 20\,kHz. We used all 49 sessions with wideband recordings (9, 8, 5, 14 and 13 per rat) and every recorded channel of each session (47--128). Only the maze running outside the cooling periods was analyzed: the span from 5\,s before the first trial to 5\,s after the last, excluding times when the septal temperature, as a 1\,s running median, deviated by more than 1\,$^\circ$C from its pre-cooling baseline, and dropping spans shorter than 30\,s. The decoded variable is the running speed released with the data, clipped at 100\,cm/s.

The mouse dataset~\cite{zempolich2026dandi001259} came from mice performing an auditory-guided forelimb lever task, with a 128-site silicon probe in secondary motor cortex (M2). Wideband signals were sampled at 30\,kHz with an Open Ephys acquisition board. We used all nine M2 sessions of eight mice (two sessions from one mouse) and all 128 channels of each. In the released files the behavior runs on a clock offset by a constant from the neural recording; we estimated this offset per session by cross-correlating the sorted units' firing rates with the lever speed and realigned the behavior accordingly. Only the active behavior epoch was analyzed. The decoded variable is the lever velocity: the rotary encoder position was interpolated onto a 1\,kHz grid, low-passed at 10\,Hz (fourth-order Butterworth, forward and backward) and differentiated.

\subsection{Spectra of sorted-unit spike waveforms}

We computed the spectra of sorted-unit spike waveforms in one session of each of the five datasets, which cover four species. Each sorted unit had to fire more than 200 times and be of good quality. For the human, Monkey~I, rat and mouse datasets, the presorted units were provided (Human: 96 units; Monkey I: 190 units; Rat: 31 units, after seven units whose averaged waveforms were slow waves rather than spikes were excluded; Mouse: 157 units). Monkey N has no sorted units, so we sorted its broadband signal with Kilosort~4~\cite{pachitariu2024spike} and kept the 27 units that Kilosort labeled `good'. The waveforms of each unit were averaged into one waveform of length $L$, which was then mean-subtracted, multiplied by a Tukey window ($\alpha = 0.5$) and zero-padded to $N = 1000$ points. With $X(f_k)$ its discrete Fourier transform at $f_k = k f_\mathrm{s}/N$, the single-sided amplitude spectrum was $A(f_k) = 2\,|X(f_k)|/L$, halved at $f_0 = 0$. Dividing by $L$ rather than by $N$ keeps $A$ in microvolts.

\subsection{Spike-tracking signal-to-noise ratio}\label{sec:method-st-SNR}

The spike counts were taken from multi-unit threshold crossings. For the raw signal, the median across channels was removed, and the signal was band-pass filtered (250--5000\,Hz, fourth-order Butterworth, forward and backward). An event was counted each time the filtered signal $u_c(t)$ of electrode $c$ rose back above $-4.5\,\sigma_c$, where $\sigma_c$ is its root mean square over the analyzed span. $n_c[w]$ is the number of events in window $w$ (200\,ms, stepped by 20\,ms). Electrodes with fewer than 2 events per second were excluded.

The re-referenced signal $\tilde{x}_c(t)$ was split into 35 contiguous bands $b$ (1--4, 4--8, 8--13 and 13--32\,Hz, then 31 logarithmically spaced bands of 0.27 octave up to 11.5\,kHz by fourth-order Butterworth filters, forward and backward), giving $\tilde{x}_{c,b}(t)$. Each band was rectified and averaged over the 200\,ms window $w$ to give its amplitude $A_{c,b}$:
\begin{equation}
  A_{c,b}[w] = \frac{1}{|W_w|} \sum_{t \in W_w} \bigl|\tilde{x}_{c,b}(t)\bigr|,
  \label{eq:st_amp}
\end{equation}
where $W_w$ is the set of samples in window $w$.

The amplitude of a band can follow the electrode's own spikes, or a modulation shared across the array such as movement or arousal. The shared part was removed by subtracting the median correlation with the events of the other electrodes; we call the remainder the spike tracking $T_{c,b}$:
\begin{equation}
  T_{c,b} = \mathrm{corr}\bigl(A_{c,b}, n_c\bigr) - \underset{j \neq c}{\mathrm{median}}\; \mathrm{corr}\bigl(A_{c,b}, n_j\bigr),
  \label{eq:st_tracking}
\end{equation}
where $\mathrm{corr}$ is the Pearson correlation over windows.

Let $G_b$ be the background power of band $b$: the geometric mean, over the band, of the median power spectral density across electrodes (Welch's method~\cite{welch1967psd}, 1\,s Hann windows, 50\,\% overlap, re-referenced signal). The st-SNR is then
\begin{equation}
  \mathrm{st-SNR}_b = \frac{T_b / \sqrt{G_b}}{\max_{b' :\, f_{b'} \le f_\mathrm{lim}} \bigl( T_{b'} / \sqrt{G_{b'}} \bigr)},
  \label{eq:st_snr}
\end{equation}
where $f_b$ is the center of band $b$. Bands with $T_b \le 0$, or outside the recording's passband or 100\,Hz--12\,kHz, were left out. The background spectrum keeps falling with frequency, so $T_b/\sqrt{G_b}$ can keep rising where the tracking itself is weak. The maximum was therefore read only up to a limit $f_\mathrm{lim}$. Starting from the band with the largest $T_b$ and moving up, $f_\mathrm{lim}$ is the last band of the contiguous run in which $G_b$ stays at or above half its value at that band ($-3$\,dB). The corner is the lowest frequency at which the st-SNR reaches half its maximum:
\begin{equation}
  f_\mathrm{c} = \min \bigl\{ f \le f_\mathrm{lim} : \mathrm{st-SNR}(f) \ge 0.5 \bigr\},
  \label{eq:st_corner}
\end{equation}
with $\mathrm{st-SNR}(f)$ interpolated log-log between band centers. The corner was computed once per dataset for Monkey~I and Monkey~N, from the session shown in Fig.~\ref{fig:st-SNR}, once per session for Monkeys~L and Ni and for the mouse, and once per rat, each rat's corner being used for all of its sessions.

The correlations used the whole recording. For the rat, only the maze periods without septal cooling were used.

\subsection{LISA feature extraction}\label{LISA_feature_extract}
LISA was computed from the broadband signal of each recording, sampled at its rate $f_\mathrm{s}$ (20--30\,kHz), through six causal steps, so that the feature can be computed in real time. Let $x_c[n]$ be sample $n$ of electrode $c$ ($c = 1, \dots, N$).

The first step is a common average reference (CAR), which removes noise and artifacts shared across the array~\cite{ludwig2009car}:
\begin{equation}
  \tilde{x}_c[n] = x_c[n] - \frac{1}{N} \sum_{j=1}^{N} x_j[n].
  \label{eq:lisa_car}
\end{equation}

The referenced signal is then filtered by a second-order Butterworth high-pass filter at the recording's spike-tracking corner $f_\mathrm{c}$ (st-SNR, see above), run causally:
\begin{equation}
  y_c[n] = b_0 \bigl( \tilde{x}_c[n] - 2\tilde{x}_c[n-1] + \tilde{x}_c[n-2] \bigr) - a_1\, y_c[n-1] - a_2\, y_c[n-2],
  \label{eq:lisa_hp}
\end{equation}
with, for $K = \tan(\pi f_\mathrm{c} / f_\mathrm{s})$,
\begin{equation}
  b_0 = \frac{1}{1 + \sqrt{2}\,K + K^2}, \qquad a_1 = 2(K^2 - 1)\, b_0, \qquad a_2 = \bigl(1 - \sqrt{2}\,K + K^2\bigr)\, b_0.
  \label{eq:lisa_hp_coef}
\end{equation}
The high-pass filter removes the local field potential and any offset, so that $y_c[n]$ has a mean of approximately zero. Full-wave rectification makes it non-negative:
\begin{equation}
  r_c[n] = \lvert y_c[n] \rvert.
  \label{eq:lisa_rect}
\end{equation}

The rectified signal is integrated by a first-order RC recursion with time constant $\tau = 100$\,ms, starting from zero at the beginning of every continuous segment:
\begin{equation}
  v_c[n] = \alpha\, v_c[n-1] + (1 - \alpha)\, r_c[n], \qquad \alpha = \exp\!\left( -\frac{1}{\tau f_\mathrm{s}} \right),
  \label{eq:lisa_rc}
\end{equation}
which gives every past sample a weight that decays exponentially with its age. This step yields a continuous, threshold-free estimate of spiking-band power, reflecting the number and amplitude of spikes near the electrode~\cite{Nason2020ALB,ESA_decoding}.

The integrator output is read once at the end of every bin of $\Delta = 20$\,ms (50\,Hz), without averaging within the bin,
\begin{equation}
  S_c[m] = v_c[n_m],
  \label{eq:lisa_sample}
\end{equation}
where $n_m$ is the last sample of bin $m$, and each reading is converted with $B = 12$ bits over a fixed full scale $F$:
\begin{equation}
  D_c[m] = \mathrm{round}\!\left( \frac{\min\{\max\{S_c[m], 0\}, F\}}{q} \right), \qquad q = \frac{F}{2^{B} - 1}.
  \label{eq:lisa_adc}
\end{equation}
$F$ is the full scale referred to the electrode ($164.4\,\mu$V), that is, the converter's input range divided by the total gain of the chain, and $q$ is the converter step; both are the same for every channel and every recording, so no per-channel mapping is needed.

Finally, to limit extreme artifacts, the codes are clipped at Tukey's fences, which gives the LISA feature
\begin{equation}
  L_c[m] = q \, \min\{\max\{D_c[m], a_c[m]\}, b_c[m]\},
  \label{eq:lisa_tukey}
\end{equation}
with
\begin{equation}
  \left\{
  \begin{aligned}
    a_c[m] &= \mathrm{round}\bigl( Q_{1,c}[m] - k\, (Q_{3,c}[m] - Q_{1,c}[m]) \bigr), \\
    b_c[m] &= \mathrm{round}\bigl( Q_{3,c}[m] + k\, (Q_{3,c}[m] - Q_{1,c}[m]) \bigr),
  \end{aligned}
  \right.
  \label{eq:lisa_fences}
\end{equation}
where $Q_{1,c}[m]$ and $Q_{3,c}[m]$ are the first and third quartiles of $D_c[1], \ldots, D_c[m]$ and $k = 3$. The fences are updated at every new code, are never frozen and use no future data; codes beyond them are clipped without rescaling, so the step stays $q$.

\subsection{Comparison of integrators}\label{sec:method-integrators}
To compare the RC integrator with the trailing window mean used by the baselines, we recovered the mean of the rectified signal over every sampling step from the RC readings of LISA,
\begin{equation}
  \bar{r}_c[m] = \frac{S_c[m] - \alpha_\Delta\, S_c[m-1]}{1 - \alpha_\Delta}, \qquad \alpha_\Delta = e^{-\Delta/\tau},
  \label{eq:int_stepmean}
\end{equation}
and averaged it over the last $n_T = T/\Delta$ steps,
\begin{equation}
  M_c[m] = \frac{1}{n_T} \sum_{k=0}^{n_T-1} \bar{r}_c[m-k],
  \label{eq:int_window}
\end{equation}
so that both integrators were computed from the same 50\,Hz output. An RC with time constant $\tau$ and a window of length $T$ average white noise of intensity $\eta^2$ to the variances
\begin{equation}
  \mathrm{Var}_{\mathrm{RC}} = \frac{\eta^2}{2\tau}, \qquad \mathrm{Var}_{\mathrm{window}} = \frac{\eta^2}{T},
  \label{eq:int_noise}
\end{equation}
so each RC was paired with a window of $T = 2\tau$ (50 and 100\,ms, 100 and 200\,ms, 200 and 400\,ms). Windows without a full history inside a trial were removed from the trial for both integrators.

To give the baselines the same integrator, we extracted them on 20\,ms windows with otherwise unchanged settings, checked that their mean over the original window reproduced the stored features, and smoothed the 20\,ms values $z_c[m]$ of each baseline with a one-pole recursion of $\tau = 100$\,ms, starting from zero in every continuous segment:
\begin{equation}
  z^{\mathrm{RC}}_c[m] = \alpha_\Delta\, z^{\mathrm{RC}}_c[m-1] + (1 - \alpha_\Delta)\, z_c[m].
  \label{eq:int_baseline_rc}
\end{equation}

For the time-constant sweep, LISA was extracted again with $\tau = 25$, 50 and 200\,ms. To model the tolerance of the capacitors, each channel was given its own time constant
\begin{equation}
  \tau_c = 100\,\mathrm{ms} \times (1 + u_c), \qquad u_c \sim \mathcal{U}(-p, p), \quad p \in \{0.1, 0.2\},
  \label{eq:int_tolerance}
\end{equation}
and the step means of Eq.~\eqref{eq:int_stepmean} were integrated again with $\tau_c$. All variants were decoded with the settings of Fig.~\ref{fig:decoding}b and compared with LISA session by session with the two-sided exact Wilcoxon signed-rank test.

\subsection{Analog implementation and bench validation}\label{sec:method-analog}
Each step of the digital chain corresponds to an analog stage that operates in continuous time. The high-pass filter of Eq.~\eqref{eq:lisa_hp} is the bilinear-transform discretization of the second-order Butterworth filter
\begin{equation}
  \frac{\mathrm{d}^2 y_c(t)}{\mathrm{d}t^2} + \sqrt{2}\,\omega_\mathrm{c} \frac{\mathrm{d} y_c(t)}{\mathrm{d}t} + \omega_\mathrm{c}^2\, y_c(t) = \frac{\mathrm{d}^2 \tilde{x}_c(t)}{\mathrm{d}t^2}, \qquad \omega_\mathrm{c} = 2\pi f_\mathrm{c},
  \label{eq:lisa_hp_analog}
\end{equation}
rectification is performed by a precision full-wave rectifier, $r_c(t) = \lvert y_c(t) \rvert$, and the recursion of Eq.~\eqref{eq:lisa_rc} is the sampled form of the RC low-pass filter
\begin{equation}
  \tau \frac{\mathrm{d}v_c(t)}{\mathrm{d}t} = -v_c(t) + r_c(t), \qquad \tau = RC,
  \label{eq:lisa_rc_analog}
\end{equation}
exact for an input held constant over each sampling interval, where $v_c(t)$ is the capacitor voltage and $R$ and $C$ are the resistance and capacitance of the integrator. The converter then reads $v_c(t)$ once every $\Delta = 20$\,ms as in Eqs.~\eqref{eq:lisa_sample} and \eqref{eq:lisa_adc}, so that only 50 readings per second leave each channel (0.6\,kbit/s at 12 bits, against 480\,kbit/s for a broadband channel sampled at 30\,kHz and 16 bits).

To validate our analog processing pipeline, we built a discrete single-channel circuit that performs the same processing in hardware. The circuit has five parts: (i) a resistive attenuator (10\,k$\Omega$ and 10\,$\Omega$; 1:1006 with the generator's 50\,$\Omega$ output) that brings the replayed signal down to its original microvolt level; (ii) an instrumentation amplifier (AD8429) with a gain of 100; (iii) a second-order Butterworth high-pass filter in the unity-gain Sallen--Key topology~\cite{sallen1955rc} (resistance is various due to different corners), followed by an inverting amplifier with a gain of 200 (both OPA1612); (iv) a precision full-wave rectifier (OPA1612); and (v) a leaky integrator, a passive RC low-pass filter ($\tau = 100$\,ms) buffered by a voltage follower (OPA388). Details of the circuit are given in Supplementary Table~3.

The raw signal after the CAR was replayed by a Keysight 33521B waveform generator at 48.8\,kS/s, so that the generator's reconstruction filter lay well above the recording's band. Each signal was replayed at 1006 times its recorded amplitude, so that after the 1:1006 attenuator it reached the board at its original amplitude. After the circuit, the signal was sampled at 50\,Hz by the 16-bit analog-to-digital converter (ADC) of a NUCLEO-H753ZI board (full scale 3.3\,V), which averaged 16 conversions per reading; for decoding, the readings were rounded to 12 bits. Three 10\,ms bursts at 2\,kHz before and after the data marked the replayed span.

For comparison, software LISA was computed from the same samples at the circuit's corner (512\,Hz for Monkey~I) and with its nominal gain, without fitting gain or offset, and the board's readings were aligned to it on the marker bursts. We replayed (1) a 12\,s stretch of one electrode from one session of each of Monkeys~I, N, L and Ni, rat MS10 and mouse m74, with the resistors of the high-pass filter set to its corner (Monkey~I: electrode 71 of indy\_20160622\_01 of which 5\,s are shown in Fig.~\ref{fig:circuit}c,e,f; the others in Supplementary Fig.~3), and (2) a whole Monkey~I session (indy\_20160927\_06, 441\,s), all 96 electrodes one at a time (Fig.~\ref{fig:circuit}d,g,h). The noise of the readout was the s.d.\ of the readings at rest, with the generator connected and its output at 0\,V. For decoding, software LISA was passed through the same 12-bit conversion and decoded with the LSTM and the transformer of the main analysis. Each network was trained five times on the same folds (fold seed 0) with initialization seeds 0--4, which set the initial weights and the order of the training batches. The software and board inputs of a seed shared both.

\subsection{Neural decoding and performance evaluation}

We evaluated decoding performance on five datasets, each with its own movement variable. In Monkey I, the decoded variable was the two-dimensional cursor velocity. In Monkey N, it was the two-dimensional finger velocity, that of the index finger and that of the middle, ring and small fingers moving together as one group. In Monkeys L and Ni, it was two-dimensional, grip force and load force. In the rat and the mouse, it was one-dimensional, the running speed and the lever velocity, respectively.

The recordings of Monkeys I, N, L and Ni were split by the trials defined in each dataset. The rat and mouse recordings have no trials of this kind, so consecutive 5~s blocks stood in for trials: for the rat, blocks of each usable span of maze running; for the mouse, blocks of the active behavior epoch. In both, the last incomplete block of a span was dropped, and windows ending within the first 0.2~s of a block were excluded from training and scoring, because they would reach into the preceding block. The trials were split at random into five folds, and each fold served once as the test set. Of the trials in the other four folds, 15\% were held out at random for validation and the remaining 85\% were used for training. Decoding accuracy was measured as the coefficient of determination, \begin{equation} R^2 = 1 - \frac{\sum_t (y_t - \hat{y}_t)^2}{\sum_t (y_t - \bar{y})^2}, \end{equation} computed on each test fold for each output dimension, averaged over output dimensions and then over the five folds. All decoding analyses were offline, as in previous studies~\cite{ESA_decoding,xu2026low}. Following Xu et al.~\cite{xu2026low}, trials were assigned to the five folds at random, so that every training set spanned the whole recording and slow drift in the signal or the behavior affected all folds alike, and the inputs of each fold were standardized per channel with the mean and standard deviation of all its training trials. For the rat, each input channel was additionally clipped at the Tukey fences (three interquartile ranges beyond the quartiles) of the training windows of each fold. For the mouse, the target was also standardized with the mean and standard deviation of the training windows of each fold.

To find the most informative band, LISA was recomputed for each dataset at 13 high-pass corners (150, 200, 300, 400, 500, 600, 800, 1000, 1400, 1700, 2000, 3000 and 4000~Hz), and each version was decoded with linear ridge regression~\cite{hoerl1970ridge} and nonlinear kernel ridge regression (KRR). Both regression decoders read the output of the LISA RC integrator (time constant 100~ms) every 20~ms. For ridge regression, the penalty $\lambda$ was chosen from 15 values spaced logarithmically from $10^{-2}$ to $10^{5}$ by $R^2$ on the validation trials; the intercept was not penalized. Kernel ridge regression used a Gaussian kernel, $k(\mathbf{x}, \mathbf{x}') = \exp(-\gamma\lVert\mathbf{x}-\mathbf{x}'\rVert^2)$, with $\gamma = g/m$, where $m$ is the median squared distance between training windows. The scale $g$ was chosen from 11 values spaced logarithmically from 0.03 to 10, and the penalty $\lambda$ from 15 values spaced logarithmically from $10^{-5}$ to $10^{2}$, jointly by $R^2$ on the validation trials. Because an exact kernel fit grows with the square of the number of windows, kernel ridge regression was fitted on every fifth window of each training trial and evaluated on every window of the validation and test trials.

LISA was compared with five baseline features: SBP, ESA, MAND and the threshold-crossing rate (TCR) at $-4.5$ and $-2.5$ times the root-mean-square (RMS) noise. Every filter in the baseline chains was forward only (causal), as for LISA; only the channel means removed before the median reference and the RMS of the TCR thresholds were taken over the whole recording. For SBP, MAND and TCR, the signal was referenced by subtracting each channel's mean and then the median across channels at every sample. For SBP~\cite{Nason2020ALB}, the referenced signal was band-pass filtered between 300 and 1000\,Hz (second-order Butterworth), rectified and subsampled to about 2\,kHz. For MAND~\cite{xu2026low}, the absolute $n$-th difference $|x[t]-x[t-n]|$ was taken at the full sampling rate, with $n = 11$ at 30\,kHz scaled in proportion to the sampling rate (9 at 24.4\,kHz). For ESA~\cite{ESA_init,ESA_decoding}, the mean across channels was subtracted at every sample. The signal was then high-pass filtered at 300\,Hz (first-order Butterworth), rectified, low-pass filtered at 12\,Hz (first-order Butterworth) and subsampled to about 1\,kHz. For TCR, the referenced signal was band-pass filtered between 250 and 5000\,Hz (fourth-order Butterworth). An event was counted each time the signal returned above $-k$ times its RMS ($k = 4.5$ or 2.5), the RMS being taken over the causally filtered recording. Every baseline was read every 20\,ms as the mean over a trailing window, 256\,ms for ESA and 200\,ms for the others.

For this comparison, we used two sequence decoders, an LSTM~\cite{hochreiter1997lstm} and a transformer~\cite{vaswani2017attention}. The LSTM had one layer of 512 units, followed by an exponential linear unit (ELU)~\cite{clevert2016elu} and a linear read-out at every time step. Its input at each step was one feature vector, the values of all channels at one 20~ms step, and the steps of a trial were presented in time order, so that each prediction could use every earlier step of the same trial. The transformer projected each feature vector linearly to 128 dimensions, added sinusoidal position codes and passed the sequence through two pre-layer-normalization encoder blocks. Each block had four-head self-attention restricted to the current and earlier steps and a 512-unit feed-forward layer with a Gaussian error linear unit~\cite{hendrycks2016gelu}. A layer normalization and a linear read-out at every step followed. Each prediction of the transformer used at most the preceding 1~s (50 steps), and it was trained on randomly placed 1~s segments of the training trials. Dropout (0.1) was applied in the transformer only, to the embedding, the attention output and the feed-forward layer. Both networks were trained with the Adam optimizer~\cite{kingma2015adam} on the mean squared error, in batches of 16 training trials shuffled every epoch, with a learning rate of $10^{-3}$ that was halved after five epochs without a lower validation loss. Training stopped 20 epochs after the lowest validation loss, or at 2000 epochs, and the weights of the epoch with the lowest validation loss were kept.

\subsection{Statistics and reproducibility}

For paired comparisons across the study, we used the two-sided exact Wilcoxon signed-rank test~\cite{wilcoxon1945ranking} on the per-session difference in $R^{2}$ (LISA minus baseline), with a significance threshold of $P<0.05$. No correction for multiple comparisons was applied. The tests were run separately for each dataset with more than two sessions (Monkey~I, $n=30$; Monkey~N, $n=7$; rat, $n=49$; mouse, $n=9$) and for each decoder. In the text, each comparison is given as the Hodges--Lehmann estimate~\cite{hodges1963location} followed by its 95\% confidence interval in brackets, the exact two-sided $P$ and the number of sessions in which LISA was higher. Significance levels are annotated in the figures as n.s. (not significant), * for $P<0.05$, ** for $P<0.01$ and *** for $P<0.001$. No statistical methods were used to predetermine sample sizes. 

A fixed random seed (0) was used throughout (seeds 0--4 for the networks of Fig.~\ref{fig:circuit}g,h): for splitting the data (the random assignment of trials to the five folds and the draw of validation trials); for initializing the network weights (PyTorch~\cite{paszke2019pytorch} default initialization); and, for the transformer, for the dropout masks and the placement of the 1~s training segments. Every feature and decoder of a session was therefore evaluated on the same folds, and every network of a session started from the same initial weights.

\section*{Data availability}

All recordings analyzed in this study are publicly available. Human: Vanhoyland et al.~\cite{vanhoyland2025single,vanhoyland2025data}, figshare, \url{https://doi.org/10.6084/m9.figshare.28319411}. Monkey~I: O'Doherty et al.~\cite{o_doherty_2017_583331}, Zenodo, \url{https://doi.org/10.5281/zenodo.583331}, with the broadband recordings in the per-session supplementary records linked there. Monkey~N: recordings of Nason et al.~\cite{NASON20213164}, released as task M2 of the FALCON benchmark~\cite{NEURIPS2024_8c2e6bb1} in the DANDI Archive, Dandiset 000953 (draft version), \url{https://dandiarchive.org/dandiset/000953/draft}. Monkeys~L and Ni: Brochier et al.~\cite{brochier2018massively}, G-Node GIN, \url{https://doi.org/10.12751/g-node.f83565}. Rat: Petersen and Buzs\'aki~\cite{petersen2020cooling,dandi:DANDI:000059_0.250624.0444}, DANDI Archive, Dandiset 000059, \url{https://doi.org/10.48324/dandi.000059/0.250624.0444}. Mouse: Zempolich and Schneider~\cite{zempolich2026dandi001259}, DANDI Archive, Dandiset 001259, \url{https://doi.org/10.48324/dandi.001259/0.261013.2200}. Source data underlying Figs.~\ref{fig:st-SNR}a--d, \ref{fig:LISA}b--g, \ref{fig:decoding}a,b, \ref{fig:rc}a--d and \ref{fig:circuit}c--h and Supplementary Figs.~1 and 2 are provided as Supplementary Data~2.

\section*{Code availability}

The code for the software and hardware implementations developed in this study is publicly available at \url{https://github.com/percyance/LISA}.

\section*{Acknowledgements}

We thank the authors who made their recordings publicly available: Vanhoyland et al.~\cite{vanhoyland2025single,vanhoyland2025data}, O'Doherty et al.~\cite{o_doherty_2017_583331}, Nason et al.~\cite{NASON20213164} and the FALCON benchmark~\cite{NEURIPS2024_8c2e6bb1}, Brochier et al.~\cite{brochier2018massively}, Petersen and Buzs\'aki~\cite{petersen2020cooling} and Zempolich and Schneider~\cite{zempolich2026dandi001259}. We are grateful to the human participants and the animals whose recordings made this study possible. The computations in this study were performed on resources of the Ohio Supercomputer Center~\cite{OSC1987,OSCAscend2022}.

\section*{Author contributions}

P.W. and L.D. conceived the study. P.W. developed the methods, wrote the code, analyzed the data and wrote the manuscript. P.W. and M.M. designed, built and tested the circuit. L.D. supervised the study and revised the manuscript.

\section*{Competing interests}

The authors declare no competing interests.

\clearpage

\bibliography{reference}

\clearpage


\section*{Supplementary material}

# Supplementary Information for

# “Spike tracking tunes a low-bandwidth analog feature for intracortical brain–computer interfaces”


Peicheng Wu, Mohammad Moulod, Lin Du


## Supplementary Figures

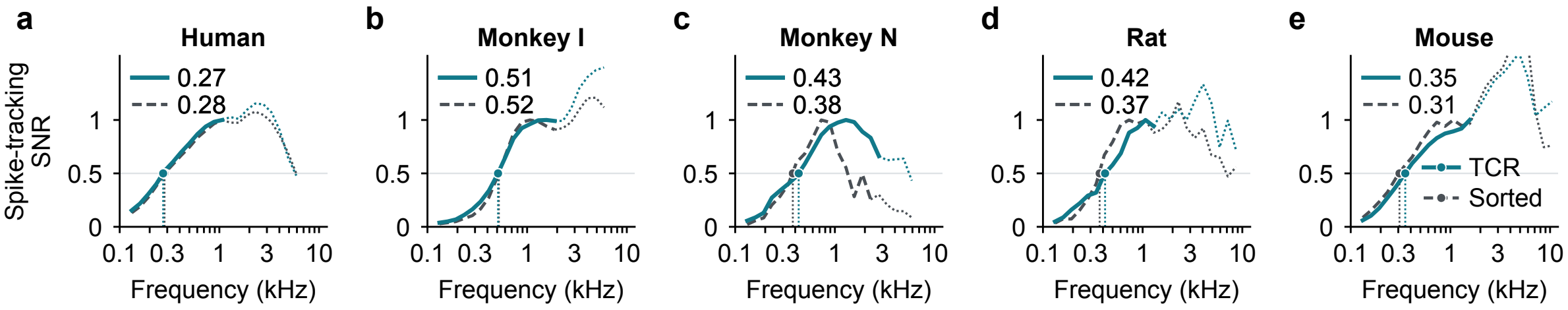


**Supplementary Figure 1. Spike-tracking SNR from threshold crossings and from sorted units.** **a–e** Normalized spike-tracking SNR of the session of Fig. 1 of each dataset. Solid, threshold crossings (TCR, $-4.5$ RMS; electrodes with at least two crossings per second); dashed, sorted units on their electrodes (all sorted units of the human and monkey recordings; in the rat and mouse, the units of Fig. 1a, each with at least 200 spikes); dotted, above the $-3$ dB frequency limit; points and numbers, 50% corners (kHz).

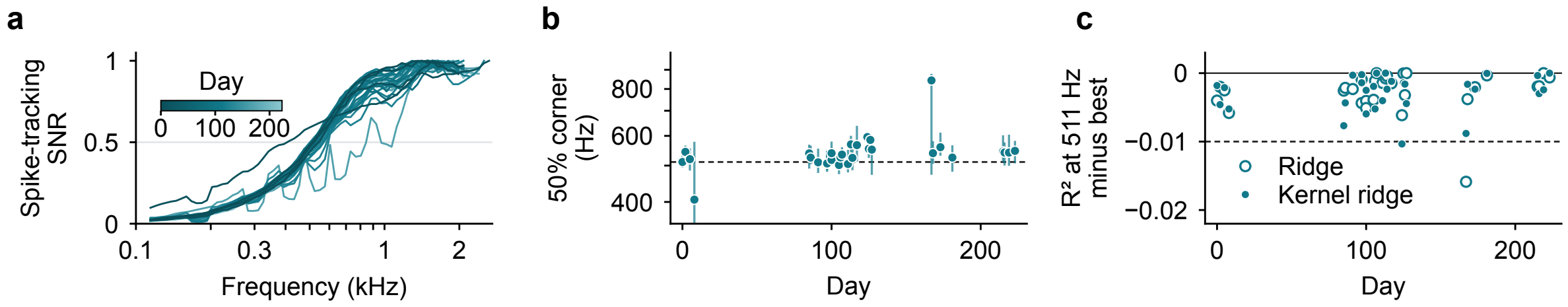


**Supplementary Figure 2. Spike-tracking SNR of Monkey I over seven months.** **a** Normalized spike-tracking SNR of the 30 sessions up to the frequency limit, colored by day since the first session. **b** 50% corner of each session; lines, 95% interval from 1,000 bootstrap resamples of the session’s electrodes; dashed line, the first session. **c** Fold-mean $R^2$ of LISA at the corner of the first session (511 Hz) minus the session’s best over the corners of Fig. 3a, with ridge (open circles) and kernel ridge regression (filled); dashed line, $-0.01$.

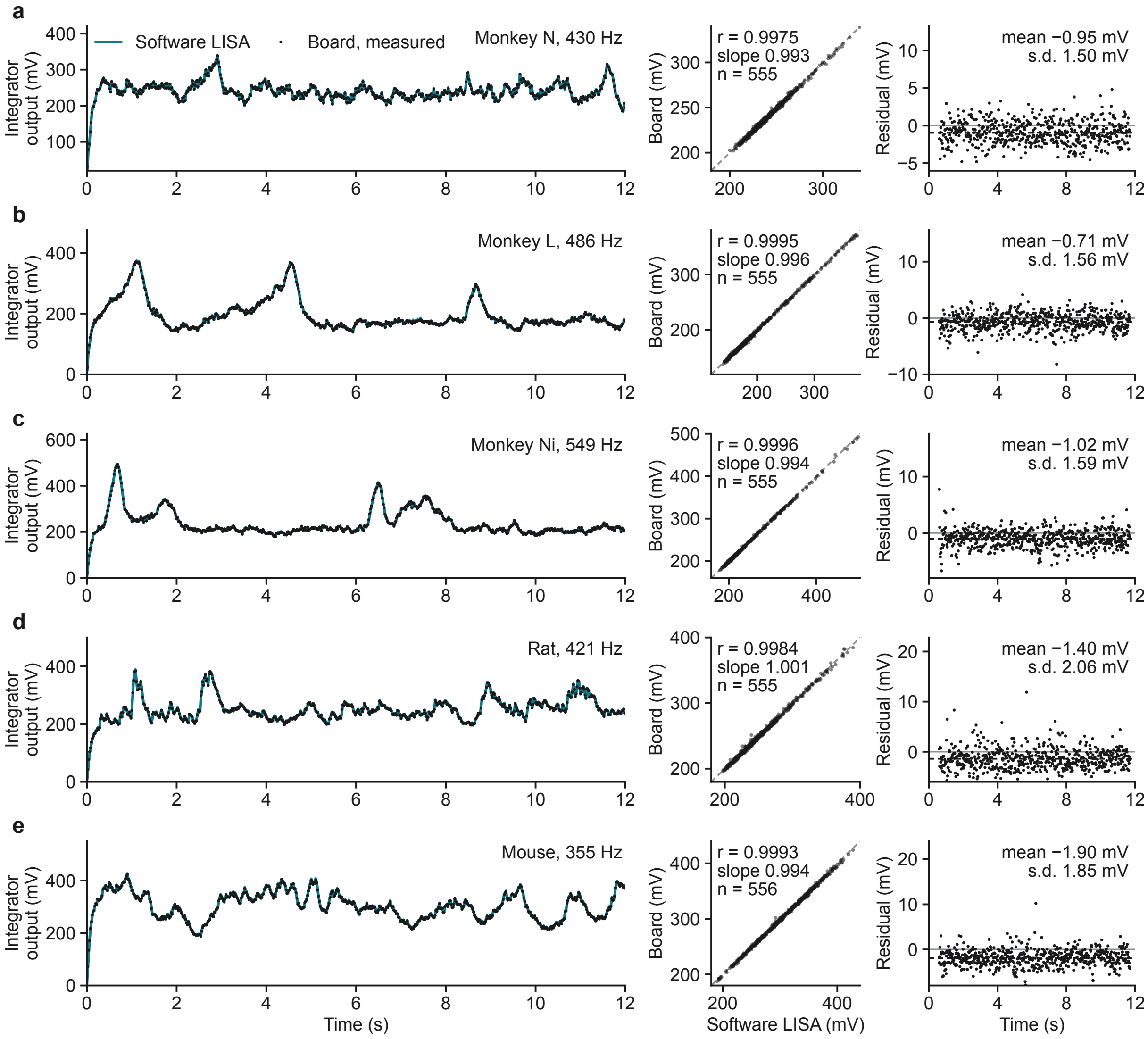


**Supplementary Figure 3. The circuit on the other recordings.** **a–e** One 12 s stretch of one electrode of Monkey N (session 2020-10-19-Run1), Monkey L (l101210-001), Monkey Ni (i140703-001), rat MS10 (170307) and mouse m74 (240815), each replayed through the circuit of Fig. 5b with the resistors of the high-pass filter set to the recording's corner (circuit corner in each row; Supplementary Table 4). Left, circuit readings (dots) and software LISA of the same samples at the circuit's corner (line), with no fitted gain or offset; middle, circuit readings against software LISA (dashed line, identity); right, residual (circuit minus software). $r$, slope, mean and s.d. over the stretch without its first 0.6 s, while the integrator charges from zero, and its last 0.3 s.

# Supplementary Tables

**Supplementary Table 1. Datasets employed in this study.** Number of animals in parentheses. Sessions, sessions analyzed (the human session for Figs. 1 and 2 only); channels, recorded channels per session; $f_s$, sampling rate.

| Dataset | Recording | Sessions | Channels | $f_s$ (kHz) | Decoded variable |
| --- | --- | ---: | ---: | ---: | --- |
| Human [1, 2] | Lateral occipital complex, Utah array | 1 | 96 | 30 | Not decoded |
| Monkey I [3] | Motor cortex, Utah array | 30 | 96 | 24.4 | 2-D cursor velocity |
| Monkey N [4, 5] | Motor cortex, Utah arrays | 7 | 96 | 30 | 2-D finger velocity |
| Monkeys L, Ni [6] | Motor cortex, Utah array | 2 | 96 | 30 | Grip and load force |
| Rats (5) [7, 8] | CA1 of hippocampus, silicon probe | 49 | 47–128 | 20 | Running speed |
| Mice (8) [9] | Secondary motor cortex, silicon probe | 9 | 128 | 30 | Lever velocity |

**Supplementary Table 2. Ablation of LISA.** Hodges–Lehmann estimate of the per-session difference in fold-mean $R^2$ (variant minus LISA), decoded with the LSTM and the transformer of Fig. 3b. Asterisks, exact two-sided Wilcoxon signed-rank test ($^{*}P < 0.05$, $^{**}P < 0.01$, $^{***}P < 0.001$); Monkeys L + Ni, two sessions, not tested. CAR, common average reference, moved after the rectifier in the second row; low-pass, a second-order filter added after the high-pass filter; $\tau$, time constant of the RC integrator (100 ms in LISA); 200 ms window, a trailing mean instead of the RC integrator. Confidence intervals and $P$ values, Supplementary Data 1.

| Change from LISA | Monkey I ($n$ = 30) | Monkey N ($n$ = 7) | Monkeys L + Ni ($n$ = 2) | Rat ($n$ = 49) | Mouse ($n$ = 9) |
| --- | --- | --- | --- | --- | --- |
| **LSTM** | | | | | |
| *Reference* | | | | | |
| No CAR | $-0.005^{***}$ | $+0.001$ | $-0.007$ | $-0.019^{***}$ | $-0.076^{**}$ |
| CAR after the rectifier | $+0.010^{**}$ | $+0.059^{*}$ | $+0.004$ | $-0.001$ | $-0.020$ |
| *Low-pass* | | | | | |
| + 2 kHz low-pass | $-0.009^{***}$ | $+0.008^{*}$ | $-0.018$ | $+0.002$ | $0.000$ |
| + 3 kHz low-pass | $-0.004^{**}$ | $+0.006$ | $-0.015$ | $+0.002$ | $+0.013$ |
| *Rectifier* | | | | | |
| Half-wave | $+0.001$ | $+0.001$ | $-0.008$ | $+0.001$ | $0.000$ |
| Square law | $+0.006^{***}$ | $+0.023^{*}$ | $-0.007$ | $+0.011^{***}$ | $-0.005$ |
| *Integrator* | | | | | |
| $\tau$ = 25 ms | $+0.019^{***}$ | $+0.040^{*}$ | $-0.002$ | $-0.007^{*}$ | $+0.078^{**}$ |
| $\tau$ = 50 ms | $+0.014^{***}$ | $+0.028^{*}$ | $+0.001$ | $+0.004$ | $+0.037^{**}$ |
| $\tau$ = 200 ms | $-0.026^{***}$ | $-0.040^{*}$ | $-0.025$ | $-0.003$ | $-0.050^{**}$ |
| 200 ms window | $-0.015^{***}$ | $-0.074^{*}$ | $-0.009$ | $-0.008^{***}$ | $-0.084^{**}$ |
| **Transformer (1 s context)** | | | | | |
| *Reference* | | | | | |
| No CAR | $-0.004^{**}$ | $+0.001$ | $-0.023$ | $0.000$ | $-0.134^{**}$ |
| CAR after the rectifier | $-0.010^{***}$ | $+0.038^{*}$ | $+0.003$ | $-0.008^{***}$ | $-0.058$ |
| *Low-pass* | | | | | |
| + 2 kHz low-pass | $-0.013^{***}$ | $+0.006$ | $+0.009$ | $0.000$ | $-0.015$ |
| + 3 kHz low-pass | $-0.005^{***}$ | $+0.005$ | $-0.001$ | $+0.003^{*}$ | $-0.010$ |
| *Rectifier* | | | | | |
| Half-wave | $+0.001$ | $+0.005$ | $0.000$ | $-0.001$ | $-0.006$ |
| Square law | $-0.002$ | $+0.019^{*}$ | $+0.011$ | $+0.011^{***}$ | $+0.001$ |
| *Integrator* | | | | | |
| $\tau$ = 25 ms | $-0.006^{***}$ | $+0.014^{*}$ | $-0.013$ | $-0.026^{***}$ | $+0.036^{*}$ |
| $\tau$ = 50 ms | $+0.001$ | $+0.019^{*}$ | $-0.009$ | $-0.010^{***}$ | $+0.032^{**}$ |
| $\tau$ = 200 ms | $-0.006^{***}$ | $-0.038^{*}$ | $-0.012$ | $-0.003$ | $-0.035^{**}$ |
| 200 ms window | $-0.006^{***}$ | $-0.073^{*}$ | $-0.006$ | $-0.008^{***}$ | $-0.123^{**}$ |

**Supplementary Table 3. Components of the single-channel LISA circuit.** Stages as in Fig. 5b. $f_c$, cut-off frequency; $Q$, quality factor; $\tau$, time constant; $R_r$, rectifier resistor. R5 and R4 set the corner of each recording (Supplementary Table 4): $f_c = 1/(2\pi C\sqrt{R_4 R_5})$ with $C$ = 10 nF (C6, C7) and $R_4 \approx 2R_5$.

| Stage | Parts | Value |
| --- | --- | --- |
| Playback | R1, R2 | 10.0 kΩ, 10.0 Ω (÷1006 with the generator’s 50 Ω) |
| | C1 | 10 nF |
| Amplifier | U1 | AD8429 |
| | R3 | 60.4 Ω (gain 100.3) |
| High-pass | U2A | OPA1612 |
| | C6, C7 | 10 nF |
| | R5, R4 | Various ($Q$ 0.71) |
| Gain | U2B | OPA1612 |
| | R6, R7 | 1.00 kΩ, 200.9 kΩ (×−200) |
| | Cf1 | 6.8 pF |
| | C8 | 1 µF, PET film |
| Rectifier | U3 | OPA1612 |
| | $R_r$ (R8–R13) | 10.0 kΩ, matched 0.1 %; $R_r$/2 = two in parallel |
| | D1, D2 | 1N4148W |
| RC | R14, C_PPS1 | 100 kΩ, 1 µF polypropylene ($\tau$ = 100 ms) |
| | U4 | OPA388, 3.3 V supply |
| ADC | R15, C2 | 1.00 kΩ, 100 nF |
| | Converter | STM32H753, 16 bit, 50 Hz |
| Supply | | ±12 V; 100 nF and 10 µF at every op-amp |

**Supplementary Table 4. High-pass corner of LISA for each recording.** Corner, 50 % spike-tracking SNR corner (Methods): one per dataset for Monkeys I and N (the session of Fig. 1), one per animal for the rats and one per session for Monkeys L, Ni and the mice. Circuit corner, $1/(2\pi C\sqrt{R_4R_5})$ of the resistors fitted to the circuit (Supplementary Table 3), with $C$ = 10 nF, for the recordings replayed through it (Fig. 5 and Supplementary Fig. 3).

| Dataset | Animal | Sessions | Corner (Hz) | Circuit corner (Hz) |
|---|---|---:|---:|---:|
| Monkey I | I | 30 | 511 | 512 |
| Monkey N | N | 7 | 433 | 430 |
| Monkeys L, Ni | L | 1 | 483 | 486 |
| | Ni | 1 | 551 | 549 |
| Rats | MS10 | 9 | 420 | 421 |
| | MS12 | 8 | 501 | |
| | MS13 | 5 | 556 | |
| | MS21 | 14 | 1082 | |
| | MS22 | 13 | 1170 | |
| Mice | m74 | 1 | 352 | 355 |
| | m75 | 1 | 381 | |
| | m76 | 1 | 348 | |
| | m77 | 1 | 803 | |
| | m78 (240812) | 1 | 307 | |
| | m78 (240813) | 1 | 801 | |
| | m79 | 1 | 366 | |
| | m80 | 1 | 339 | |
| | m81 | 1 | 354 | |

# Supplementary Data

**Supplementary Data 1** (Excel workbook). Sheets 1–4: statistics of the analyses of LISA’s integrator and chain, one row per dataset, decoder and comparison: number of sessions, Hodges–Lehmann estimate of the per-session difference in fold-mean $R^2$, its exact 95% confidence interval, exact two-sided Wilcoxon signed-rank $P$ and the number of sessions with a positive difference. (1) Each baseline with its window mean and with an RC of $\tau = 100$ ms, and LISA against each baseline with the RC; (2) LISA with $\tau = 25$, 50 and 200 ms against $\tau = 100$ ms; (3) a different time constant on every channel, $100\,\mathrm{ms}\times(1+u_c)$ with $u_c$ uniform in $\pm10\%$ or $\pm20\%$, against LISA; (4) the ablation of Supplementary Table 2. Sheet 5: the high-pass corner of LISA in every decoded session and the session it was measured on (Supplementary Table 4).

**Supplementary Data 2** (Excel workbook). Source data of the graphs in Figs. 1a–d, 2b–g, 3a,b, 4a–d and 5c–h and Supplementary Figs. 1, 2 and 3, one sheet per panel or group of panels.

# Supplementary References



\end{document}